\documentclass[11pt,a4paper]{article}
\usepackage[T1]{fontenc}
\usepackage{lmodern}
\usepackage[width=15.6cm,height=23.5cm,footskip=30pt]{geometry}
\usepackage{amsmath,amssymb,amsthm,microtype,needspace,booktabs}
\usepackage[hidelinks,
  pdftitle={Epistemic Pairwise Maximin Share for Three Types and One Additional Agent},
  pdfauthor={Michal Feldman, Amos Fiat, Yael Nissan}]{hyperref}
\usepackage[nameinlink,capitalize,noabbrev]{cleveref}
\newtheorem{theorem}{Theorem}
\newtheorem{corollary}{Corollary}
\newtheorem{lemma}{Lemma}
\theoremstyle{definition}
\newtheorem{definition}{Definition}
\newtheorem{remark}{Remark}
\newcommand{\cP}{\mathcal P}
\newcommand{\arxiv}[1]{\href{https://arxiv.org/abs/#1}{\mbox{arXiv:#1}}}
\newcommand{\cF}{\mathcal F}
\newcommand{\proofstep}[1]{\par\medskip\noindent\textit{#1.}\enspace}
\newcommand{\casehead}[1]{\par\smallskip\noindent\textit{#1.}\enspace}

\newcommand{\authornote}[2]{%
  \begingroup
  \renewcommand{\thefootnote}{#1}%
  \NoHyper\footnotetext{#2}\endNoHyper
  \endgroup
}

\title{Epistemic Pairwise Maximin Share\\
  for Three Types and One Additional Agent}
\author{Michal Feldman$^\ast$ \qquad Amos Fiat$^\dagger$ \qquad Yael Nissan$^\ddagger$}
\date{December 2026}

\begin{document}
\maketitle
\authornote{}{This project has been partially funded by the European Research Council (ERC) under the European Union's Horizon Europe Program (FACT, grant agreement No.~101170373), by an Amazon Research Award, and by the Israel Science Foundation Breakthrough Program (grant No.~2600/24).}
\authornote{$\ast$}{Tel Aviv University, Israel. Email \href{mailto:mfeldman@tauex.tau.ac.il}{\texttt{mfeldman@tauex.tau.ac.il}}.}
\authornote{$\dagger$}{Tel Aviv University, Israel. Email \href{mailto:fiat@tau.ac.il}{\texttt{fiat@tau.ac.il}}.}
\authornote{$\ddagger$}{Tel Aviv University, Israel. Email \href{mailto:yaelshemesh@mail.tau.ac.il}{\texttt{yaelshemesh@mail.tau.ac.il}}.}

\begin{abstract}
We study epistemic pairwise maximin share (EPMMS) for the allocation of indivisible goods. An allocation is EPMMS if, for every agent, there exists an allocation in which she receives the same bundle and is PMMS-satisfied with respect to every other agent.

We show that EPMMS allocations exist for additive valuations whenever all but one of the agents are of at most three types. The additional agent may have an arbitrary additive valuation.

Building on the three-agent construction from prior work, we first prove that EPMMS allocations exist for four agents. This result was also obtained in independent work. We then show how to replace each of the first three agents by an arbitrary number of agents of the same type. In both cases, we construct a partition without knowing the additional agent's valuation. Whichever bundle she chooses, the remaining goods can be allocated so that every other agent is EPMMS-satisfied in the original instance.
\end{abstract}

\section{Introduction}
Consider the problem of fairly allocating a set of indivisible goods among agents with additive valuations. For two agents, the canonical solution is the cut-and-choose mechanism. One agent partitions the goods into two bundles and the other chooses her preferred bundle. By maximizing the value of her less preferred bundle, the cutter guarantees herself her maximin share.

Caragiannis et al.~\cite{CKMPSW} proposed a natural generalization of the cutter's guarantee to more than two agents. Given an allocation and two agents $i$ and $j$, suppose that $i$ were to repartition their combined goods into two bundles and receive the one she values less. Could she obtain a value strictly higher than the value of her current bundle? An allocation is \emph{pairwise maximin share} (PMMS) if the answer is negative for every ordered pair of agents.

PMMS allocations need not exist. Aziz~\cite{Aziz} gave a counterexample with four additive agents, followed by counterexamples with three agents due to G\"olz~\cite{Goelz} and Bei et al.~\cite{Bei}. Feldman and Nissan~\cite{FN} showed that PMMS allocations need not exist even for three agents who share the same strict ranking of the goods.

Suppose now that an agent observes only her own bundle. Can she partition the remaining goods among the other agents so that she is PMMS-satisfied with respect to each of them? If so, we say that she \emph{accepts} her bundle. Feldman, Fiat, Nissan, and Ponitka~\cite{FFNP} introduced \emph{epistemic PMMS} (EPMMS), which requires that every agent accept her own bundle. Importantly, different agents may have different allocations of the remaining goods in mind.

Feldman et al.~\cite{FFNP} proved that EPMMS allocations exist for three agents and for any number of agents of two types, where agents of the same type have the same valuation function.

\subsection{Our Result}
We first prove that EPMMS allocations exist for four additive agents. The same result was obtained independently by Cohen, Teh, Goldberg, and Wooldridge~\cite[Theorem~3.1]{CTGW}. We then extend our proof to three types and one additional agent.

\begin{theorem}\label{thm:types}
Every instance with additive valuations in which all but one of the agents are of at most three types admits an EPMMS allocation.
\end{theorem}

Each of the three types may occur with arbitrary multiplicity. Since any three agents are of at most three types, \cref{thm:types} implies the following result.

\begin{corollary}[Four agents]\label{cor:four}
Every instance with four additive agents admits an EPMMS allocation.
\end{corollary}

\paragraph{Our approach.}
To prove \cref{cor:four}, we build on the three-agent proof of Feldman et al.~\cite{FFNP}. In that proof, the first two agents construct a partition into three bundles. The third agent chooses a favorite bundle. Depending on her choice, the first two agents either divide the two remaining bundles between them or return to an earlier partition.

What changes when we add a fourth agent? Suppose we have a partition into four bundles, one accepted by the first agent, one by the second, and two by the third. If the fourth agent chooses one of the two bundles accepted by the third agent, the third agent can take the other. But what if the fourth agent chooses one of the other two bundles? We construct \emph{two} earlier partitions, one for each of these choices.

Cohen et al.~\cite{CTGW} consider all four agents simultaneously and rotate the roles of three of them. In our proof, we fix the last agent in advance and construct all three partitions without knowing her valuation.

Three partitions still suffice regardless of the number of agents of each type. We construct them so that the earlier partition associated with a type works for \emph{every} bundle of that type that the additional agent may choose.

\subsection{Related Work}
The epistemic approach to fair division goes back to Aziz et al.~\cite{ABCG}, who studied envy-freeness when each agent observes the bundles of a subset of the agents. Caragiannis et al.~\cite{CGRSV} introduced epistemic envy-freeness up to any good (EEFX) and gave a polynomial-time algorithm for additive valuations. Akrami and Rathi~\cite{AR} established the existence of EEFX allocations for arbitrary monotone valuations. For two agents, EPMMS coincides with PMMS, which need not exist for monotone valuations~\cite{BMP}.

For bivalued valuations, Feldman et al.~\cite{FFNP} established the existence of allocations satisfying the stronger guarantee of epistemic groupwise maximin share. For two types of agents and one additional agent, Cohen et al.~\cite[Theorem~4.1]{CTGW} showed that EPMMS can be attained together with a further guarantee. Each agent either receives her maximin share for the entire instance or is PMMS-satisfied in the actual allocation.

Another line of work restricts the number of goods. For every $n\geq 3$, Wu, Hou, and Dong~\cite{WHD} gave an instance with $n$ agents and $n+6$ goods that admits no PMMS allocation. An EPMMS allocation always exists when there are at most $n+6$ goods~\cite[Theorem~4.3]{CTGW}.

For general additive valuations, Feldman et al.~\cite{FFNP} gave a polynomial-time algorithm for computing a $4/5$-EPMMS allocation. Subsequent work improved the approximation guarantee to $2(\sqrt{2}-1)$~\cite{FN}, $5/6$~\cite{Wang}, and $0.904$~\cite{CTGW}.

\section{Model and Preliminaries}\label{sec:model}
We consider a set $N$ of $n$ agents and a set $M$ of $m$ indivisible goods. Each agent $i$ has an additive valuation $v_i:2^M\to\mathbb R_{\geq 0}$, i.e., $v_i(S)=\sum_{g\in S}v_i(g)$ for every $S\subseteq M$, where $v_i(g)$ denotes $v_i(\{g\})$. Agents with the same valuation are of the same \emph{type}.

Write $[k]=\{1,\ldots,k\}$, with $[0]=\varnothing$. Let $\Pi_k(S)$ denote the set of partitions of $S$ into $k$ possibly empty bundles. We distinguish bundles by their positions, so that two empty bundles can be assigned to different agents. An \emph{allocation} $X=(X_i)_{i\in N}$ is a partition of $M$ in which agent $i$ receives $X_i$. The two-agent maximin share~\cite{Budish} of agent $i$ for $S$ is
\[
 \mu_i(2,S)=\max_{(U,V)\in\Pi_2(S)}\min\{v_i(U),v_i(V)\}.
\]

\begin{definition}[PMMS~\cite{CKMPSW}]
An allocation $X$ is PMMS if, for every pair of distinct agents $i,j\in N$,
\[
 v_i(X_i)\geq\mu_i(2,X_i\cup X_j).
\]
\end{definition}

\begin{definition}[Accepting a bundle]\label{def:accept}
Agent $i$ \emph{accepts} a bundle $S\subseteq M$ if there exists a partition $(T_1,\ldots,T_{n-1})$ of $M\setminus S$ into $n-1$ bundles such that
\[
 v_i(S)\geq\mu_i(2,S\cup T_j)\qquad\text{for every }j\in[n-1].
\]
We call $(S,T_1,\ldots,T_{n-1})$ a \emph{certificate} for $S$ with respect to agent $i$. If no such partition exists, we say that agent $i$ \emph{rejects} $S$.
\end{definition}

\begin{definition}[EPMMS~\cite{FFNP}]
An allocation $X$ is EPMMS if every agent accepts her bundle.
\end{definition}

The same partition must satisfy all $n-1$ inequalities for agent $i$, but it may differ from the actual allocation. In particular, once $i$ accepts $S$, she continues to accept it regardless of how we redistribute the goods outside $S$.

Consider two disjoint bundles $U,V$ such that $v_i(U)\geq v_i(V)$. By additivity,
\begin{equation}\label{eq:additive}
 \mu_i(2,U\cup V)\leq\frac{v_i(U)+v_i(V)}{2}\leq v_i(U).
\end{equation}
Thus, in any partition of $M$ into $n$ bundles, agent $i$ accepts her favorite bundle. The partition itself serves as a certificate.

\paragraph{Repartitioning the most preferred bundles.}
A \emph{leximin partition} with respect to $v_i$ lexicographically maximizes the vector of bundle values sorted in nondecreasing order~\cite{PR}. The following lemma generalizes the cut used in the three-agent proof of Feldman et al.~\cite{FFNP}.

\begin{lemma}[{\cite[Lemma~3.2]{CTGW}}]\label{lem:cut}
Given a partition of $M$ into $n$ bundles and $k\in[n]$, agent $i$ can repartition the union of her $k$ most preferred bundles into $k$ bundles, each of which she accepts.
\end{lemma}
\begin{proof}
Let $i$ compute a leximin partition of the union of these $k$ bundles into $k$ bundles. The minimum value among the new bundles is at least the minimum value among the $k$ original bundles. Thus, for every new bundle $U$ and every untouched bundle $V$, we have $v_i(U)\geq v_i(V)$, and hence $v_i(U)\geq\mu_i(2,U\cup V)$ by~\eqref{eq:additive}.

Suppose that for two new bundles $U,V$, we have $v_i(U)<\mu_i(2,U\cup V)$. Then $U\cup V$ can be partitioned into two bundles, each worth strictly more than $\min\{v_i(U),v_i(V)\}$. Replacing $U,V$ by these two bundles strictly improves the sorted vector, contradicting the choice of a leximin partition. Thus, the resulting partition of $M$ certifies every new bundle.
\end{proof}

\paragraph{Labeled partitions.}
In a \emph{labeled partition}, each bundle is labeled by a single agent who accepts it. An agent may label several bundles. We refer to a bundle labeled $A$ as an $A$-bundle.

\begin{definition}[Cutting a prefix]\label{def:prefix}
Order the bundles from most to least preferred by agent $i$, breaking ties arbitrarily unless specified otherwise. To \emph{cut a prefix of length $k$}, agent $i$ computes a leximin partition of the union of the first $k$ bundles into $k$ bundles and labels each of them by $i$. All other bundles and their labels remain unchanged.

To \emph{cut through} a bundle is to cut the prefix ending at it. The \emph{shortest prefix containing an $A$-bundle} consists of the first $A$-bundle and all bundles preceding it. The shortest prefix containing $r$ $A$-bundles ends at the $r$th $A$-bundle.
\end{definition}

By \cref{lem:cut}, $i$ accepts all $k$ bundles. For $k=1$, she simply relabels a favorite bundle.
\section{From Three Agents to Four}\label{sec:four}
We first revisit the three-agent proof of Feldman et al.~\cite[Theorem~6.1]{FFNP}. We present it in terms of two partitions. This formulation will suggest how to extend the proof to four agents.

We label each bundle by one agent who accepts it and call a bundle labeled $A$ an $A$-bundle. Several bundles may carry the same label.

Order the bundles from most to least preferred by agent $i$, breaking ties arbitrarily unless specified otherwise. To \emph{cut a prefix} of length $k$, agent $i$ applies \cref{lem:cut} to the first $k$ bundles and labels the resulting bundles by $i$. All other bundles retain their labels. To \emph{cut through} a bundle is to cut the prefix ending at it. For $k=1$, the cut simply relabels a favorite bundle.

\subsection{Three Agents}\label{sec:three}
Let the agents be $A,B,C$. Agent $A$ computes a leximin partition of $M$ into three bundles $X,Y,Z$. She accepts all three bundles. Suppose, without loss of generality, that $v_B(Y)\geq v_B(Z)\geq v_B(X)$. Since $Y$ is a favorite bundle of $B$, we can label $Y$ by $B$. Labeling $X$ and $Z$ by $A$ gives $\cP_1$ in \cref{tab:three}.

In $B$'s order $Y,Z,X$, the first $A$-bundle is $Z$. Thus, the shortest prefix containing an $A$-bundle is $(Y,Z)$. Agent $B$ cuts this prefix, obtaining two bundles $Y',Z'$ that she accepts by \cref{lem:cut}. This gives $\cP_2$, in which $X$ remains unchanged.

\begin{table}[!ht]
\centering
\begin{tabular}{@{}lcc@{}}
\toprule
Partition & $A$-bundles & $B$-bundles\\
\midrule
$\cP_1$ & $X,\ Z$ & $Y$\\
$\cP_2$ & $X$ & $Y',\ Z'$\\
\bottomrule
\end{tabular}
\caption{The two partitions for three agents. Agent $C$ chooses from $\cP_2$.}\label{tab:three}
\end{table}

Let $C$ choose a favorite bundle in $\cP_2$. If she chooses one of $Y',Z'$, give $B$ the other and give $A$ the bundle $X$. If she chooses $X$, return to $\cP_1$ and give $Y$ to $B$ and $Z$ to $A$.

The second case illustrates the role of the epistemic relaxation. The same bundle $X$ appears in both partitions. In $\cP_2$, it is a favorite bundle of $C$, so $\cP_2$ certifies it for her. In $\cP_1$, it is one of two $A$-bundles. Thus, we can give $X$ to $C$ and still have one bundle for each of $A$ and $B$.

\subsection{Four Agents}
Let the agents be $A,B,C,D$. We show that $A,B,C$ can construct a partition into four bundles such that, whichever bundle $D$ chooses, the remaining goods can be allocated to $A,B,C$ in bundles they accept.

Consider the three partitions in \cref{tab:four}. In the first two rows, the roles of $A$ and $B$ are reversed from \cref{tab:three}, and we denote the bundle they preserve by $Z$. The same symbol in different rows denotes the same bundle of goods. The last partition, $\cP_3$, contains two $C$-bundles, an $A$-bundle $X$, and a $B$-bundle $Z$. If $D$ chooses a $C$-bundle, we can immediately allocate the other three bundles according to their labels. If she chooses $X$, we need a partition in which $X$ is one of two $A$-bundles. Similarly, if she chooses $Z$, we need a partition in which $Z$ is one of two $B$-bundles.

\begin{table}[!ht]
\centering
\begin{tabular}{@{}lccc@{}}
\toprule
Partition & $A$-bundles & $B$-bundles & $C$-bundles\\
\midrule
$\cP_1$ & $A_1$ & $B_1,\ Z$ & $C_1$\\
$\cP_2$ & $A_2,\ X$ & $Z$ & $C_2$\\
$\cP_3$ & $X$ & $Z$ & $C_3,\ C_4$\\
\bottomrule
\end{tabular}
\caption{The three partitions for four agents. The bundle $Z$ is preserved in all three partitions, and $X$ is preserved in the last two.}\label{tab:four}
\end{table}

The difficulty is to preserve $Z$. Starting from $\cP_1$, agent $A$ can cut through the first $B$-bundle in her order, leaving the other $B$-bundle, $Z$, untouched. However, if $C$ strictly prefers $Z$ to both $A$-bundles in $\cP_2$, then $C$ cannot cut through an $A$-bundle without also cutting $Z$. We choose $\cP_1$ so as to rule out precisely this possibility.

\begin{proof}[Proof of \cref{cor:four}]
We construct the three partitions in \cref{tab:four}. We list the labels in any order. For example, $(A,B,B,C)$ denotes one $A$-bundle, two $B$-bundles, and one $C$-bundle.

\proofstep{Choosing $\cP_1$}
Consider all partitions whose labels form one of the following multisets.
\begin{equation}\label{eq:fourfamily}
 (A,B,B,C),\qquad (A,B,B,B),\qquad (A,A,B,C),\qquad (A,A,A,B).
\end{equation}
Such a partition exists. Indeed, let $B$ compute a leximin partition of $M$ into four bundles and let $A$ label a favorite bundle. The other three bundles are labeled $B$.

For each such partition $\cP$, let $R(\cP)$ denote the bundles carrying the repeated label. Choose a partition minimizing the value that $C$ assigns to her favorite bundle in $R(\cP)$. Denote this minimum by
\[
 \lambda=\min_{\cP}\max_{U\in R(\cP)}v_C(U).
\]
The minimum exists since there are finitely many labeled partitions.

We claim that the minimum is attained by a partition in which the repeated label appears exactly twice. Suppose that in a minimizing partition the repeated label appears three times. By symmetry, assume the labels are $(A,B,B,B)$. Let $A$ cut the shortest prefix of her order containing a $B$-bundle. The labels are now $(A,A,B,B)$, and both untouched $B$-bundles are worth at most $\lambda$ to $C$.

Let $C$ label a favorite bundle. If she labels an $A$-bundle, the two $B$-bundles are unchanged. If she labels a $B$-bundle, then each $A$-bundle is worth at most as much to her as that $B$-bundle, and hence at most $\lambda$. In either case the resulting partition attains the minimum.

Fix such a minimizing partition $\cP_1$. Without loss of generality, assume that $B$ is the repeated label, so $\cP_1$ has labels $(A,B,B,C)$. Since the minimum was taken over all four possibilities in~\eqref{eq:fourfamily}, we have the following observation.
\begin{equation}\label{eq:fourkey}
\begin{gathered}
 \text{In every partition labeled $(A,A,B,C)$ or $(A,A,A,B)$,}\\
 \text{some $A$-bundle is worth at least $\lambda$ to $C$.}
\end{gathered}
\end{equation}

\proofstep{Constructing $\cP_2$}
Starting from $\cP_1$, let $A$ cut the shortest prefix containing a $B$-bundle. Denote the untouched $B$-bundle by $Z$. Since $Z$ is one of the two $B$-bundles in $\cP_1$, we have $v_C(Z)\leq\lambda$. We distinguish between two cases.

\casehead{Case 1. The prefix does not contain the $C$-bundle}
The labels are $(A,A,B,C)$. This is $\cP_2$.

\casehead{Case 2. The prefix contains the $C$-bundle}
The labels are $(A,A,A,B)$. By~\eqref{eq:fourkey}, some $A$-bundle is worth at least $\lambda\geq v_C(Z)$ to $C$. Thus, an $A$-bundle is a favorite bundle of $C$. Relabel it by $C$ to obtain $\cP_2$. This step only changes a label.

\proofstep{Constructing $\cP_3$}
In both cases, $\cP_2$ has labels $(A,A,B,C)$ and its unique $B$-bundle is $Z$. Applying~\eqref{eq:fourkey} to $\cP_2$, we again find an $A$-bundle worth at least $v_C(Z)$ to $C$. Order the bundles according to $C$, placing $A$-bundles before $B$-bundles in case of ties. Let $C$ cut the shortest prefix containing an $A$-bundle. This prefix consists of either the $A$-bundle alone or the $C$-bundle followed by the $A$-bundle. In particular, it excludes $Z$. Denote the untouched $A$-bundle by $X$. The resulting partition $\cP_3$ has labels $(A,B,C,C)$, as desired.

\proofstep{Allocating the goods}
Let $D$ choose a favorite bundle in $\cP_3$.
\begin{itemize}
\setlength{\itemsep}{2pt}
\item If $D$ chooses a $C$-bundle, use $\cP_3$.
\item If $D$ chooses $X$, use $\cP_2$, where $X$ is one of two $A$-bundles.
\item If $D$ chooses $Z$, use $\cP_1$, where $Z$ is one of two $B$-bundles.
\end{itemize}
In each case, $D$ keeps the very bundle she chose, with $\cP_3$ as her certificate. In the corresponding partition, the remaining bundles carry the labels $A,B,C$, one each. Giving each of them to the agent whose label it carries yields an EPMMS allocation.
\end{proof}

\section{From Four Agents to Three Types and One Additional Agent}\label{sec:types}
To prove \cref{thm:types}, we show that, as in the four-agent case, we can offer the additional agent $D$ a choice of $n$ bundles without knowing her valuation.

\begin{lemma}\label{lem:choose}
Consider $n-1$ agents with additive valuations of at most three types. There exists a partition $\cP\in\Pi_n(M)$ such that for every $U\in\cP$, the goods in $M\setminus U$ can be allocated to the $n-1$ agents so that each of them accepts her bundle with respect to $M$ and $n$.
\end{lemma}

For $n=1$ the claim is immediate. For $n=2$, take a leximin partition of the goods into two bundles according to the first agent. For $n=3,4$, the claim follows from the constructions in \cref{sec:four}.

Suppose that $n\geq 5$. Partition the $n-1$ agents into three nonempty groups $A,B,C$ of sizes $a,b,c$, respectively, where all agents in the same group have the same valuation. If there are fewer than three types, we can split a type into several groups. We refer to the groups as types and write $v_A,v_B,v_C$ for their valuations. In particular, $a+b+c=n-1$.

We now label bundles by types, since agents of the same type accept the same bundles. We write $(x,y,z)$ for the numbers of bundles labeled $A$, $B$, and $C$, respectively. For example, $\cP_1$ in \cref{tab:four} has counts $(1,2,1)$.

\begin{table}[!ht]
\centering
\begin{tabular}{@{}lccc@{\hspace{1.8em}}l@{}}
\toprule
& \multicolumn{3}{c}{Number of bundles} & \\
\cmidrule(lr){2-4}
Partition & $A$ & $B$ & $C$ & Bundle chosen by $D$ in $\cP_3$\\
\midrule
$\cP_1$ & $a$ & $b+1$ & $c$ & any $B$-bundle\\
$\cP_2$ & $a+1$ & $b$ & $c$ & any $A$-bundle\\
$\cP_3$ & $a$ & $b$ & $c+1$ & any $C$-bundle\\
\bottomrule
\end{tabular}
\caption{The three partitions for $a,b,c$ agents of types $A,B,C$, respectively, and one additional agent $D$. Setting $a=b=c=1$ gives the counts in \cref{tab:four}.}\label{tab:types}
\end{table}

The numbers in \cref{tab:types} alone do not suffice. Suppose, for example, that $D$ chooses a $B$-bundle in $\cP_3$. In order to use $\cP_1$, the particular bundle that $D$ chose must also be a $B$-bundle in $\cP_1$. We will therefore preserve \emph{all} $b$ of these bundles. Similarly, all $a$ bundles labeled $A$ in $\cP_3$ will also be labeled $A$ in $\cP_2$.

The main difference from the four-agent case is that when $A$ cuts through the first $B$-bundle, the prefix may contain several $C$-bundles. We show that $C$ can regain the same number of bundles, one at a time, without cutting any of the remaining $B$-bundles.

\begin{proof}[Proof of \cref{lem:choose} for $n\geq 5$]
We construct the three partitions in \cref{tab:types}.

\proofstep{Choosing $\cP_1$}
Fix type $C$. We seek a partition with one extra $B$-bundle. As in the four-agent proof, we first allow more than one extra bundle, and allow either $A$ or $B$ to have the extra bundles. Specifically, consider the family $\cF$ of labeled partitions with counts
\begin{equation}\label{eq:start}
 (a,\ b+s,\ c+1-s)\quad\text{or}\quad(a+s,\ b,\ c+1-s),\qquad 1\leq s\leq c+1.
\end{equation}
For $a=b=c=1$, this is precisely the family in~\eqref{eq:fourfamily}. To see that $\cF$ is nonempty, let $B$ compute a leximin partition of $M$ into $n$ bundles and label all of them by $B$. Let $A$ cut her $a$ most preferred bundles. The resulting counts are $(a,b+c+1,0)$.

For each partition in $\cF$, consider the value that $C$ assigns to her favorite among \emph{all} bundles labeled by the type with extra bundles. Choose $\cP_0$ to minimize this value. Without loss of generality, assume that $\cP_0$ has $s$ extra $B$-bundles, i.e., its counts are $(a,b+s,c+1-s)$. Let
\[
 \lambda=\max\{v_C(U):U\text{ is a $B$-bundle in }\cP_0\}.
\]
By the minimality of $\lambda$, we obtain the following counterpart of~\eqref{eq:fourkey}.
\begin{equation}\label{eq:key}
\begin{gathered}
 \text{In every partition with counts $(a+t,b,c+1-t)$, where $1\leq t\leq c+1$,}\\
 \text{some $A$-bundle is worth at least $\lambda$ to $C$.}
\end{gathered}
\end{equation}
Indeed, every such partition belongs to $\cF$, and $A$ is the type with extra bundles.

We first show that we can attain the minimum with exactly one extra $B$-bundle. Before each cut by $C$, we order the current bundles from most to least preferred by $C$, placing $A$-bundles before $B$-bundles in case of ties.

\casehead{Case 1. Type $B$ has one extra bundle}
If $s=1$, the counts are $(a,b+1,c)$, so we take $\cP_1=\cP_0$.

\casehead{Case 2. Type $B$ has more than one extra bundle}
Let $A$ cut the shortest prefix containing $s-1$ bundles labeled $B$. Exactly $b+1$ bundles labeled $B$ remain. Each is unchanged from $\cP_0$ and hence worth at most $\lambda$ to $C$. If $A$ gained $t$ bundles, the counts are now
\begin{equation}\label{eq:restore}
 (a+t,\ b+1,\ c-t),\qquad 1\leq t\leq c.
\end{equation}
Indeed, $t$ is the number of bundles in the prefix previously labeled $B$ or $C$. There are exactly $s-1$ such $B$-bundles and at most $c+1-s$ such $C$-bundles. Thus $1\leq s-1\leq t\leq c$.

We claim that as long as $t>0$, type $C$ can cut through the first $A$-bundle without cutting any $B$-bundle. To see this, consider the first bundle in $C$'s order whose label is either $A$ or $B$. Suppose it is a $B$-bundle $W$. Let $C$ cut the prefix ending at $W$. All bundles preceding $W$ are labeled $C$, so this changes the counts to
\[
 (a+t,\ b,\ c+1-t).
\]
By the tie-breaking rule, every $A$-bundle is worth strictly less than $v_C(W)\leq\lambda$ to $C$. Since the cut left all $A$-bundles unchanged, this contradicts~\eqref{eq:key}.

Thus the first such bundle is labeled $A$. Having $C$ cut through this bundle decreases $t$ by one in~\eqref{eq:restore} and leaves all $b+1$ bundles labeled $B$ unchanged. Repeating this step until $t=0$ gives a partition $\cP_1$ with counts $(a,b+1,c)$. Since each $B$-bundle is still worth at most $\lambda$ to $C$, this partition attains the minimum.

\proofstep{Constructing $\cP_2$}
In $\cP_1$, let $A$ cut the shortest prefix containing a $B$-bundle. The $b$ remaining $B$-bundles are each worth at most $\lambda$ to $C$. We distinguish between two cases.

\casehead{Case 1. The prefix contains no $C$-bundle}
The counts are $(a+1,b,c)$, as desired.

\casehead{Case 2. The prefix contains $k\geq 1$ bundles labeled $C$}
The number of $A$-bundles increases by $k+1$, and the counts are now
\[
 (a+k+1,\ b,\ c-k).
\]
By~\eqref{eq:key} with $t=k+1$, some $A$-bundle is worth at least $\lambda$ to $C$. Since every $B$-bundle is worth at most $\lambda$ to $C$, type $C$ can cut through the first $A$-bundle without cutting any $B$-bundle. This increases the number of $C$-bundles by one and decreases the number of $A$-bundles by one.

After each cut, the $b$ bundles labeled $B$ are unchanged and~\eqref{eq:key} still applies as long as $A$ has an extra bundle. After $k$ cuts, the counts are $(a+1,b,c)$, as desired.

\proofstep{Constructing $\cP_3$}
Denote the partition obtained in either case by $\cP_2$. Applying~\eqref{eq:key} with $t=1$, we can have $C$ cut through the first $A$-bundle once more without cutting a $B$-bundle. The resulting partition $\cP_3$ has counts $(a,b,c+1)$. All $a$ of its $A$-bundles occur in $\cP_2$, and all $b$ of its $B$-bundles occur in $\cP_1$.

For example, let $a=b=c=2$ and suppose that $A$ cuts both $C$-bundles together with the first $B$-bundle in $\cP_1$. The first two cuts by $C$ give $\cP_2$, and the third gives $\cP_3$. Each arrow indicates the type making the cut.
\[
 \underbrace{(2,3,2)}_{\cP_1}\xrightarrow{A}(5,2,0)
 \xrightarrow{C}(4,2,1)\xrightarrow{C}\underbrace{(3,2,2)}_{\cP_2}
 \xrightarrow{C}\underbrace{(2,2,3)}_{\cP_3}.
\]

\proofstep{Giving up a bundle}
Fix any bundle $U$ in $\cP_3$. We distinguish between three cases.
\begin{itemize}
\setlength{\itemsep}{3pt}
\item If $U$ is labeled $C$, remove $U$ from $\cP_3$, which has $c+1$ bundles labeled $C$.
\item If $U$ is labeled $A$, remove $U$ from $\cP_2$, where it is one of the $a+1$ bundles labeled $A$.
\item If $U$ is labeled $B$, remove $U$ from $\cP_1$, where it is one of the $b+1$ bundles labeled $B$.
\end{itemize}
In each case we are left with a partition of $M\setminus U$ with counts $(a,b,c)$. Assigning the bundles according to their labels proves the lemma.
\end{proof}

\begin{proof}[Proof of \cref{thm:types}]
Apply \cref{lem:choose} to the $n-1$ agents other than $D$. Let $D$ choose a favorite bundle $U$ in the resulting partition. For every other bundle $V$ in this partition, $v_D(U)\geq v_D(V)$. By~\eqref{eq:additive}, $D$ accepts $U$. By \cref{lem:choose}, we can allocate the remaining goods to the other agents so that each accepts her bundle in the original instance. This gives an EPMMS allocation.
\end{proof}

\begin{remark}[Beyond additive valuations]
\Cref{thm:types,cor:four} hold more generally for PMMS-feasible valuations~\cite{AAGMM,FFNP}. We use additivity only in~\eqref{eq:additive}, where it suffices that for every agent $i$ and every two disjoint bundles $U,V$,
\[
 v_i(U)\geq v_i(V)\quad\Longrightarrow\quad v_i(U)\geq\mu_i(2,U\cup V).
\]
This condition is equivalent to PMMS-feasibility.
\end{remark}

\section{Discussion}
Does every instance with five additive agents admit an EPMMS allocation? If two of the five agents have the same valuation, we can take any of the other three as the additional agent in \cref{thm:types}. Thus, it suffices to consider five agents with distinct valuations.

A second question is whether EPMMS allocations always exist for four types of additive agents. By \cref{thm:types}, such an allocation exists whenever one of the types consists of a single agent. The first case left open by our result is that of eight agents, two of each type. Extending \cref{thm:types} to four types and one additional agent would settle both questions.

More generally, do EPMMS allocations always exist for additive valuations? If not, what is the largest $\alpha$ for which every instance admits an $\alpha$-EPMMS allocation? Here, $\alpha$-EPMMS relaxes the inequality in \cref{def:accept} to $v_i(S)\geq \alpha\mu_i(2,S\cup T_j)$. The best known guarantee is $0.904$~\cite[Theorem~6.1]{CTGW}. 

\paragraph{AI disclosure.}
The results in this paper were obtained with the assistance of ChatGPT Astra.
The authors have rewritten the statements and proofs, provided their own
explanations, and take full responsibility for the paper.

\end{document}